\documentclass[journal]{IEEEtran}
\usepackage{amsmath,amssymb,amsfonts,amsthm}
\usepackage{algorithm}
\usepackage{array}
\usepackage[caption=false,font=normalsize,labelfont=sf,textfont=sf]{subfig}
\usepackage{textcomp}
\usepackage{stfloats}
\usepackage{url}
\usepackage{verbatim}
\usepackage{graphicx}
\usepackage{cite}
\usepackage{amsthm}
\usepackage{algorithmicx}
\usepackage{algpseudocode}
\usepackage{tabularx}
\usepackage{xcolor}
\usepackage{subcaption}
\usepackage{tcolorbox} 

\usepackage{booktabs}
\usepackage{multirow}
\usepackage{geometry}
\DeclareMathOperator*{\argmax}{arg\,max}

\newtheorem{definition}{Definition}

\usepackage{booktabs}
\usepackage{xcolor}
\usepackage{multirow}

\begin{document}

\title{\textit{SubmodTSO}: Effective Blackbox Test Suite Optimization using Submodular Objectives}

\author{Twumasi Mensah-Boateng,~\IEEEmembership{Student,~IEEE,} Jing Yuan,~\IEEEmembership{Member,~IEEE,} Hyunsook Do,~\IEEEmembership{Member,~IEEE}
\thanks{T. Mensah-Boateng, J. Yuan and H. Do are with the Department of Computer Science and Engineering, University of North Texas, Denton, TX 76205 USA (e-mail:
TwumasiMensah-Boateng@my.unt.edu; Jing.Yuan@unt.edu; Hyunsook.Do@unt.edu).}
\thanks{This work has been submitted to the IEEE for possible publication. Copyright may be transferred without notice, after which this version may no longer be accessible.}}

\markboth{Journal of \LaTeX\ Class Files,~Vol.~14, No.~8, August~2021}%
{Shell \MakeLowercase{\textit{et al.}}: A Sample Article Using IEEEtran.cls for IEEE Journals}


\maketitle

\begin{abstract}
Regression test optimization approaches such as test suite minimization, test case selection and test case prioritization aim to reduce testing cost by selecting or prioritizing test cases that maximize fault detection rather than executing the entire test suite under limited testing budgets. However, most existing techniques trade effectiveness for computational efficiency, or vice versa, by relying on heuristic optimization methods that lack theoretical guarantees and produce stochastic solutions, making their results difficult to reproduce consistently. We introduce \textit{SubmodTSO}, a unified framework that formulates diversity-based regression test optimization as monotone submodular function maximization. To the best of our knowledge, this is the first work to model both test suite minimization and test case prioritization within the submodular optimization framework. \textit{SubmodTSO} defines a family of diversity-enforcing submodular objective functions that can be efficiently optimized using an accelerated greedy algorithm, enabling scalable test selection and prioritization while providing theoretical approximation guarantees for test suite minimization. The framework operates entirely in the black-box setting, requiring only test artifacts as input without access to source code. We evaluate \textit{SubmodTSO} with multiple submodular functions (facility location, log-determinant, and graph-cut) on the Defects4J v2.0 benchmark for both test suite minimization and test case prioritization, comparing against state-of-the-art black-box baselines. Experimental results demonstrate that \textit{SubmodTSO} provides a unified solution to both problems and consistently achieves a superior trade-off between fault-detection effectiveness and computational efficiency, outperforming existing methods while providing a principled optimization framework with provable guarantees.

\end{abstract}


\section{Introduction}
\label{sec:introduction}

Software testing is essential for identifying faults before software release; however, it competes with other pre-release activities for limited time and computational resources. As software systems grow in complexity, executing every test within release deadlines and computational budgets becomes impractical. Consequently, regression testing research treats test execution as an optimization problem, either by removing obsolete and redundant test cases through test case selection and test suite minimization or ordering test cases to detect faults earlier through test case prioritization \cite{yoo2012regression}.

Regression testing techniques are broadly classified into two categories based on the availability of software artifacts: white-box and black-box. White-box techniques use source code structural information, such as statement, branch, or method coverage~\cite{henard2016comparing}, whereas black-box techniques rely on requirements documents or test artifacts such as test inputs, test execution history, or test script text without requiring access to source code~\cite{spieker2017reinforcement, Chen2024}. While white-box approaches have been predominantly investigated, empirical evidence suggests that their advantage over black-box approaches is limited. Henard et al.\ reported that the best-performing white-box technique achieved at most a 4\% higher fault detection rate than the best-performing black-box technique \cite{henard2016comparing}. Black-box testing also offers practical advantages including preserving source code privacy and avoiding the overhead of code instrumentation. Moreover, it remains applicable even when the source code is unavailable. A key challenge, however, is scalability, as black-box techniques have traditionally relied on computationally expensive pairwise comparisons. Miranda et al. addressed this limitation with the FAST family of techniques, which employ locality-sensitive hashing to prioritize one million test cases in under 20 minutes \cite{miranda2018fast}. Together, these findings suggest that black-box techniques provide a compelling balance among effectiveness, practicality, and scalability.

Many black-box regression testing techniques formulate test case selection as the problem of maximizing diversity among the selected test cases \cite{chen2010art}. This objective is shared by both test suite minimization and test case prioritization, where the goal is to select test cases that are dissimilar to those already chosen. The underlying intuition is that diverse test cases are more likely to exercise different program behaviors and reveal distinct faults, whereas similar test cases tend to provide redundant information and detect the same faults. This objective underlies a broad class of diversity-based testing (DBT) techniques, including Adaptive Random Testing, which seeks to distribute test cases evenly across the input domain \cite{chen2004art}. As a result, regression testing has yet to fully benefit from the theoretical guarantees and efficient algorithms developed for submodular maximization. In particular, submodular maximization provides a principled framework for modeling the diminishing returns property inherent in test suite diversity, thereby reducing redundancy among selected test cases while allowing for efficient optimization algorithms with provable approximation guarantees.

In this work, we introduce \textit{SubmodTSO} (Submodular Test Suite Optimization), a unified framework that formulates regression test optimization as monotone submodular maximization. Building upon our work~\cite{tmb2026falcon} on facility location-based submodular optimization for black-box test case prioritization, \textit{SubmodTSO} generalizes the formulation to both test case prioritization (TCP) and test suite minimization (TSM) through a family of diversity-enforcing monotone submodular objective functions. This formulation enables the use of highly efficient optimization algorithms with provable approximation guarantees. Specifically, \textit{SubmodTSO} leverages the accelerated lazy greedy algorithm \cite{minoux1978accelerated} to dramatically reduce selection time while preserving solution quality. We evaluate \textit{SubmodTSO} on the Defects4J v2.0 benchmark \cite{just2014defects4j} for both regression testing problems, demonstrating consistent improvements over state-of-the-art methods in both fault-detection effectiveness and computational efficiency.
Our key new contributions are as follows:
\begin{itemize}
  \item \textbf{Formulation.} We formulate regression test optimization as monotone submodular maximization and introduce \textit{SubmodTSO}, a unified framework that models both TCP and TSM using a family of objective functions that capture test-suite diversity. To the best of our knowledge, this is the first submodular optimization framework that unifies both regression test optimization problems with theoretical approximation guarantees.

  \item \textbf{Algorithms and guarantees.} We show that \textit{SubmodTSO} objectives can be efficiently optimized using the accelerated lazy greedy algorithm \cite{minoux1978accelerated}. For TSM, we show that \textit{SubmodTSO} achieves a tight $(1-1/e)$-approximation guarantee \cite{nemhauser1978analysis}, which is the best achievable polynomial-time approximation for monotone submodular maximization under a cardinality constraint unless $\mathrm{P}=\mathrm{NP}$.

  \item \textbf{Evaluation.} We evaluate \textit{SubmodTSO} on the Defects4J v2.0 benchmark \cite{just2014defects4j} for both TCP and TSM, comparing against state-of-the-art black-box baselines FAST \cite{miranda2018fast} and LTM \cite{pan2024ltm}, respectively. Across both tasks, \textit{SubmodTSO} consistently achieves a better balance between fault-detection effectiveness and efficiency.
\end{itemize}

The remainder of this paper is organized as follows. Section~\ref{sec:related} reviews related work on diversity-based testing, search-based methods and submodular optimization. Section~\ref{sec:methodology} presents the \textit{SubmodTSO} framework, objective functions, optimization algorithms and their theoretical guarantees. Sections~\ref{sec:experiment} and~\ref{sec:results} describe the experimental setup and present the evaluation results. Section~\ref{sec:discussion} discusses the implications of our findings, Section~\ref{sec:threats} outlines threats to validity, and Section~\ref{sec:conclusion} concludes the paper.

\section{Related Work}
\label{sec:related}

\subsection{Diversity-Based Testing}
\label{sec:related_diversity}

Early TSM and TCP techniques relied on code coverage to identify redundant tests or to reorder tests to enhance the effectiveness of the test suite. These approaches require source code instrumentation, which incurs overhead and precludes applicability when source code is unavailable. Henard et al.~\cite{henard2016comparing} found that the best white-box techniques hold at most a 4\% advantage in fault detection rate over the best black-box techniques and that the two families detect largely the same faults. Given this small difference in effectiveness, researchers increasingly explored black-box alternatives that avoid instrumentation costs while retaining comparable fault-detection performance. The key intuition is that dissimilar tests tend to exercise different program behaviors and therefore expose different faults, motivating both TSM and TCP techniques that favor tests dissimilar from those already selected.~\cite{chen2010art}.

Several black-box instantiations of this diversity principle exist. Hemmati et al.~\cite{hemmati2013achieving} proposed a family of similarity-based test case selection techniques that reduce cost and improve fault detection by selecting diverse subsets. Further, clustering-based methods group tests by similarity and select representatives from each cluster~\cite{liu2011user, hemmati2015industrial}, but their quality depends on clustering parameters that are hard to tune without ground-truth fault information, and they offer no guarantee on subset quality relative to the optimum. 

Miranda et al.~\cite{miranda2018fast} addressed the scalability bottleneck of pairwise comparisons with the FAST family, which uses minhashing and locality-sensitive hashing to prioritize a million test cases in under 20 minutes. For FAST, the most precise variant iteratively selects the test farthest from the cumulative signature of the already-ordered tests, while faster variants sample randomly from a candidate set. Neither FAST nor the clustering- or similarity-based methods explicitly model redundancy through an objective function or provide approximation guarantees for the selected test set. This limitation also applies to the search-based methods discussed next.

\vspace*{-5pt}
\subsection{Search-Based Methods}
\label{sec:related_search}

A second line of work frames test selection as a global optimization problem solved with evolutionary search. Pan et al.~\cite{pan2023atm} proposed ATM, a black-box TSM technique that preprocesses test code, transforms it into abstract syntax trees, compares the trees with four tree-based similarity measures, and applies a genetic algorithm to search for a diverse subset under a budget. ATM achieved a fault detection rate 0.19 higher than FAST-R on average, at a substantially longer runtime. Pan et al.~\cite{pan2024ltm} then proposed LTM, which replaces the tree-based similarity in ATM with embeddings from pre-trained language models and uses a genetic algorithm to search the minimized suite. As the first reported application of large language models to TSM, LTM achieves a higher fault detection rate than ATM while minimizing test suites approximately five times faster on average, addressing the scalability limitations of tree-based similarity. 

Despite their strong performance, ATM and LTM inherit two fundamental limitations of evolutionary search. First, evolutionary search is inherently non-deterministic, requiring multiple independent runs per program version to obtain statistically reliable results, multiplying computational cost. Second, the search provides no guarantee on solution quality relative to the optimum; the genetic algorithm evaluates each candidate subset as a whole and offers no bound on how far the returned suite falls from the best possible one. \textit{SubmodTSO} addresses both limitations by formulating test optimization as monotone submodular maximization, yielding a deterministic, single-run technique solved by an accelerated greedy algorithm with a provable approximation guarantee. The next subsection introduces this framework.

\vspace*{-8pt}
\subsection{Submodular Optimization}
\label{sec:related_submodular}

Submodular functions are set functions that capture diminishing returns. That is, the marginal value of an element decreases as the set it joins grows~\cite{nemhauser1978analysis, bilmes2022submodularity}. This property makes submodular maximization a natural model for problems involving diversity, coverage, and representation. In test optimization, this corresponds to the intuition that adding a highly similar test to an already diverse suite provides limited additional benefit. Nemhauser et al.~\cite{nemhauser1978analysis} established that for monotone submodular functions under a cardinality constraint, a greedy algorithm that repeatedly selects the element of largest marginal gain returns a solution within a factor $(1 - 1/e) \approx 0.63$ of the optimum---a bound that is optimal for polynomial-time algorithms unless $\text{P} = \text{NP}$~\cite{feige1998threshold}.

This combination of a simple algorithm and a worst-case guarantee has driven applications across many fields. Lin and Bilmes~\cite{lin2011class} expressed document summarization as submodular coverage and diversity maximization; Krause et al.~\cite{krause2008efficient} applied submodular optimization to sensor placement in water distribution networks; and Wei et al.~\cite{wei2015submodularity} applied it to data subset selection and active learning. To keep greedy selection scalable, \textit{SubmodTSO} adopts the accelerated lazy greedy algorithm of Minoux~\cite{minoux1978accelerated}, which exploits submodularity to re-evaluate only a small number of candidates per iteration, reducing the standard $O(n^2)$ cost to an empirical $O(n \log n)$ without changing the selected solution. These properties are particularly attractive for test optimization, where suites may contain tens of thousands of tests and exhaustive search is infeasible. 

Existing diversity-based testing techniques already perform iterative diversity maximization, but they do so implicitly through heuristics rather than through an explicit submodular objective. Hence, prior approaches could not leverage the approximation guarantees and optimization techniques available in the submodular optimization. However, our recent work FALCON ~\cite{tmb2026falcon} used the facility location function---a submodular function which models representativeness---to prioritize the most diverse test cases for TCP. \textit{SubmodTSO} extends FALCON  by formulating test suite optimization as monotone submodular maximization, unifying TCP and TSM within a single optimization framework and with a $(1-1/e)$ approximation guarantee for TSM.

\section{Problem Formulation and Methodology}
\label{sec:methodology}

Regression testing is either seen as a selection problem or a prioritization problem. Given a test suite $T$ and some fixed budget $k$, the goal of diversity-based test suite minimization is to find a subset $S \subset T$ of $k$ most dissimilar test cases from $T$. Harman \cite{Harman2011morto} observed that when studying regression test optimization, test suite minimization and test case selection are synonymous from an optimization point of view. Therefore, from an optimization perspective, our test suite minimization approach could be applied to test case selection problems. Diversity-based test case prioritization on the other hand seeks a permutation $T'$ of the test suite $T$ that prioritizes the most dissimilar test cases for early execution. Both problems are NP-hard and are therefore typically tackled using heuristic algorithms. In this work, we formulate both TSM and TCP within a unified optimization framework, where diversity-promoting submodular objective functions guide the selection process.

Submodular functions are set functions that capture the principle of \emph{diminishing returns}: the  incremental value of an element decreases as the set it is added to grows. 

\begin{definition}[Submodularity]
\label{def:submodularity}
A set function $f: 2^{T} \rightarrow \mathbb{R}$ is \emph{submodular}
if, for all $S \subseteq S' \subseteq T$ and $x \in T \setminus S'$,

\vspace*{-8pt}
\begin{equation}
\label{eq:submodularity}
f(S \cup \{x\}) - f(S) \;\geq\; f(S' \cup \{x\}) - f(S').
\end{equation}

Where $\Delta_{f}(x \mid S) = f(S \cup \{x\}) - f(S)$ is the
\emph{marginal gain} of adding element $x$ to set $S$.
\end{definition}

Further, a set function is \emph{monotone} if $f(S) \leq f(S')$ whenever $S \subseteq S'$; that is, adding elements never decreases the objective value.

\vspace*{-8pt}
\subsection{Problem Formulation}
\label{sec:formulation}

We study two regression testing tasks: TSM, which reduces a test suite by removing obsolete and redundant tests while preserving fault-detection capability, and TCP, which reorders test cases to accelerate fault detection. 

Following the original formulation of TSM as redundancy removal by Rothermel et al.~\cite{rothermel2002empirical}, we reformulate the problem as selecting the $k$ most diverse test cases, treating redundancy removal as its complementary optimization objective.

\begin{definition}[Test Suite Minimization]
    \label{def:tsm}
    
    Given a test suite $T$ of $n$ test cases, a budget $k < n$, and a set
    function $f: 2^{T} \rightarrow \mathbb{R}_{+}$ measuring the quality of
    a subset, the goal is to find

    \begin{equation}
        S^{*} = \argmax_{S \subseteq T,\; |S| = k} f(S).
    \end{equation}
\end{definition}

TCP aims to identify an ordering of the test suite that accelerates fault detection by scheduling the most informative test cases early in the execution. Consistent with our diversity-based formulation, the objective is to construct a permutation that maximizes the diversity of the executed prefix at each step, thereby promoting early fault detection. Rothermel et al.~\cite{rothermel2001prioritizing} formalized the TCP problem as follows:

\begin{definition}[Test Case Prioritization]
\label{def:tcp}
Given a test suite $T$ of $n$ test cases, the set $\Pi$ of all permutations of $T$, and an objective function $g: \Pi \rightarrow \mathbb{R}$ measuring the quality of an ordering, the goal is to find

\begin{equation}
    \pi^{*} = \argmax_{\pi \in \Pi} g(\pi).
\end{equation}
\end{definition}

We instantiate $g$ with the Average Percentage of Faults Detected (APFD)~\cite{rothermel2001prioritizing}, which measures how quickly a test ordering detects faults:

\begin{equation}
\label{eq:apfd}
    g(\pi) = 1 - \frac{\pi_{1} + \pi_{2} + \cdots + \pi_{m}}{nm}
             + \frac{1}{2n},
\end{equation}

where $m$ is the number of faults and $\pi_{i}$ is the position of the first test that reveals fault $i$. A larger $g(\pi)$ indicates faster fault detection. Because fault locations are unknown prior to test execution~\cite{yoo2012regression}, TCP cannot optimize $g$ directly and instead relies on a surrogate objective, as discussed in the next subsection.

\vspace*{-10pt}
\subsection{\textit{SubmodTSO}: Submodular Objectives for DBT}
\label{sec:objectives}

In regression testing, test-suite \textit{diversity} is one of the most widely used surrogate objectives, based on the assumption that similar test cases are likely to detect the same fault; therefore prioritizing dissimilar test cases will lead to finding more distinct faults~\cite{henard2016comparing}. This principle underlies the diversity-based testing (DBT) framework. 

Following the DBT paradigm, we present \textit{SubmodTSO}, a family of monotone submodular objectives for regression test optimization that explicitly promote test-suite diversity. \textit{SubmodTSO} defines three submodular objective functions, each capturing test-suite diversity through a different mechanism: the facility location function (representativeness), the graph cut function (representativeness with a redundancy penalty), and the log-determinant function (volumetric diversity). The facility location function is always monotone, whereas the graph cut and log-determinant functions are monotone only under a readily verifiable condition on their parameters, stated below. When this condition is satisfied, the greedy algorithm in Section~\ref{sec:algorithms} achieves the standard $(1 - 1/e)$ approximation guarantee for TSM.

In the rest of this paper, we use $\mathrm{sim}\colon T \times T \rightarrow \mathbb{R}_{\geq 0}$ to denote a similarity function between test cases. Let $W \in \mathbb{R}^{n \times n}$ denote the corresponding similarity matrix, where each entry $w_{i,j} = \mathrm{sim}(t_{i}, t_{j})$ represents the similarity between test cases $t_i$ and $t_j$. We use $S \subseteq T$ to denote a selected subset of test cases. Constructing $W$ starts by first encoding each test case into a feature representation, then measuring pairwise similarity between the encoded tests. Prior work has represented test cases using string-based methods, abstract syntax trees~\cite{pan2023atm}, and more recent approaches use large language models trained on code~\cite{pan2024ltm}. The choice of similarity function depends on the underlying test case representation. Traditional encodings commonly rely on distance-based measures such as Jaccard, Euclidean, Levenshtein, Manhattan, and cosine similarity~\cite{pan2022test}. For LLM-based embeddings, cosine and Euclidean similarity are the most widely adopted measures \cite{pan2024ltm}. Accordingly, our framework supports both.

\vspace{0.2cm}

\subsubsection*{Facility Location}

The facility location function models \emph{representativeness} by scoring a subset by how well its members cover the remaining test cases. In the classical facility location problem~\cite{cornuejols1983uncapacitated}, a set of facilities is chosen to serve a set of customers, each customer being served by its most valuable facility. Analogously, in test suite optimization, each test case serves as both a potential facility and a customer, and the quality of a selected subset is determined by how well every test case in the test suite is represented by its most similar selected test case.

\begin{definition}[Facility Location
Function~\cite{cornuejols1983uncapacitated}]
\label{def:facility_location}

Given a similarity function $\mathrm{sim}$, the facility location function $f_{\mathrm{FL}}: 2^{T} \rightarrow \mathbb{R}_{+}$ is

\begin{equation}
\label{eq:fl}
    f_{\mathrm{FL}}(S) = \sum_{t \in T} \max_{s \in S} \mathrm{sim}(t, s).
\end{equation}

\noindent
where $s$ is a test case in the selected subset $S$ and $t$ is a test case from the original test suite $T$.
\end{definition}

\noindent The facility location function is monotone and submodular whenever similarities are non-negative and $f_{\mathrm{FL}}(\emptyset) = 0$~\cite{cornuejols1983uncapacitated}.

\vspace{0.2cm}

\subsubsection*{Graph Cut}

The graph cut function also models representativeness, but augments it with an explicit penalty for redundancy within the selected subset. The graph cut function views the similarity matrix as a weighted graph and rewards a subset for its total similarity to the full suite while penalizing similarity among its own members. A trade-off parameter $\lambda$ balances the two terms.

\begin{definition}[Graph Cut
Function~\cite{bilmes2022submodularity, jegelka2011submodularity}]
\label{def:graph_cut}
Given a non-negative similarity matrix $W$ and a trade-off parameter $\lambda \geq 0$, the graph cut function $f_{\mathrm{GC}}: 2^{T} \rightarrow \mathbb{R}$ is

\begin{equation}
\label{eq:gc}
    f_{\mathrm{GC}}(S) = \sum_{i \in S} \sum_{j \in T} w_{i,j}  - \lambda \sum_{i \in S} \sum_{j \in S} w_{i,j}.
\end{equation}

where $w_{i,j}$ is the similarity between test case $i$ and $j$, $\lambda$ is the diversity penalty factor, $S$ is the selected subset and $T$ is the original test suite.
\end{definition}

\noindent The first term rewards selecting tests that are similar to the suite as a whole and the second penalizes redundancy among selected tests. The graph cut function is submodular for every $\lambda \geq 0$ and monotone for $\lambda < 0.5$~\cite{bilmes2022submodularity}. Intuitively, when $\lambda < 0.5$ the global representation term always dominates the redundancy penalty, so every marginal gain is non-negative. We therefore restrict $\lambda$ to the range $[0, 0.5)$, which keeps $f_{\mathrm{GC}}$ monotone submodular.

\vspace{0.2cm}

\subsubsection*{Log-Determinant}

The log-determinant function models \emph{volumetric} diversity. It associates each test case with a feature vector and scores a subset by the log-volume of the parallelotope spanned by the selected vectors. A subset of mutually dissimilar tests spans a larger volume than a subset of redundant ones, so maximizing the log-determinant favors diverse subsets. The log-determinant function is the maximization objective of determinantal point processes \cite{kulesza2010structured}, where it serves as a repulsion mechanism: test cases deemed similar by the kernel matrix are less likely to be selected together.

\begin{definition}[Log-Determinant
Function~\cite{kulesza2010structured}]
\label{def:log_determinant}
Given a positive semi-definite similarity kernel matrix $L \in \mathbb{R}^{n \times n}$ and a regularization parameter $\delta > 0$, the log-determinant function $f_{\mathrm{LD}}: 2^{T} \rightarrow
\mathbb{R}$ is

\begin{equation}
\label{eq:ld}
    f_{\mathrm{LD}}(S) = \log \det\!\left(L_{S} + \delta I\right),
\end{equation}

where $L_{S}$ is the $|S| \times |S|$ principal submatrix of $L$ indexed by the elements of $S$, and $I$ is the identity matrix of the same dimension.
\end{definition}

\noindent The regularization term $\delta I$ serves two purposes. (1) It guarantees that $L_{S} + \delta I$ is positive definite, so the determinant is strictly positive and the logarithm is well defined even when $L_{S}$ is singular due to redundant tests. (2) It controls monotonicity. The log-determinant function is submodular for every $\delta > 0$~\cite{kulesza2010structured}. It is additionally monotone when every eigenvalue of $L_{S} + \delta I$ is at least one~\cite{anari2020isotropy}. Because $L$ is positive semi-definite, its eigenvalues are non-negative, and adding $\delta I$ shifts every eigenvalue upward by $\delta$; setting $\delta \geq 1$ therefore guarantees a minimum eigenvalue of at least one and makes $f_{\mathrm{LD}}$ monotone submodular. We adopt $\delta \geq 1$, which places the log-determinant function alongside facility location and graph cut as a monotone submodular member of the family.

Table~\ref{tab:objectives} summarizes the three objectives. All three objective functions are submodular and monotone under the stated parameter conditions. The classic result of Nemhauser, Wolsey, and Fisher~\cite{nemhauser1978analysis} establishes that the greedy algorithm achieves a $(1-1/e)$-approximation for maximizing a monotone submodular function under a cardinality constraint. Consequently, the greedy algorithm (see Section~\ref{sec:algorithms}) yields a $(1-1/e)$-approximation for TSM regardless of which of the three objectives is chosen.

\begin{table}[!th]
    \centering
    \caption{The \textit{SubmodTSO} objective family. All three functions are submodular and each is monotone under the stated condition.}
    \vspace*{-3pt}
    \label{tab:objectives}
    \begin{tabular}{@{}llll@{}}
        \toprule
        Objective & Diversity notion & Submodular & Monotone when \\
        \midrule
        $f_{\mathrm{FL}}$ & Representativeness & Always & Always \\
        $f_{\mathrm{GC}}$ & Representativeness $+$ & Always & $\lambda < 0.5$ \\
                          & redundancy penalty   &        &                \\
        $f_{\mathrm{LD}}$ & Volumetric diversity & Always & $\delta \geq 1$ \\
        \bottomrule
    \end{tabular}
    \vspace*{-8pt}
\end{table}

\vspace*{-3pt}
\subsection{A Unified Greedy Algorithm for TSM and TCP}
\label{sec:algorithms}

We now present \textit{SubmodTSO-greedy} (Algorithm \ref{alg:lazy_greedy}), an accelerated greedy algorithm \cite{minoux1978accelerated} that provides theoretical guarantees for maximizing monotone submodular functions. The algorithm iteratively selects the test case with the highest marginal gain given a specific objective function (see Table \ref{tab:objectives}) until it builds out the solution. 

\begin{algorithm}[ht]
\caption{\textit{SubmodTSO-greedy}}
\label{alg:lazy_greedy}
\begin{algorithmic}[1]
\Ensure Test suite $T$, budget $k \leq |T|$, monotone submodular function $f$
\Require Selection sequence $\langle t_{1}, \ldots, t_{k} \rangle$, selected set $S$
\State $S \leftarrow \emptyset$
\State $\Delta(t) \leftarrow f(\{t\}) - f(\emptyset)$ for all $t \in T$
\State $\mathrm{lastUpdated}(t) \leftarrow 0$ for all $t \in T$
\State $Q \leftarrow$ max-heap over $T$ with priorities
       $\Delta(\cdot)$
\For{$i = 1$ to $k$}
    \While{$\mathrm{lastUpdated}(Q.\mathrm{peek}()) < i$}
        \State $t \leftarrow Q.\mathrm{peek}()$
        \State $\Delta(t) \leftarrow f(S \cup \{t\}) - f(S)$
               \label{line:lazy_eval}
        \State $\mathrm{lastUpdated}(t) \leftarrow i$
        \State $Q.\mathrm{update}(t, \Delta(t))$
    \EndWhile
    \State $t_{i} \leftarrow Q.\mathrm{pop}()$
    \State $S \leftarrow S \cup \{t_{i}\}$
\EndFor
\If{$k = |T|$}
    \State \Return $\langle t_{1}, \ldots, t_{k} \rangle$
\Else
    \State \Return $S$
\EndIf
\end{algorithmic}
\vspace*{-3pt}
\end{algorithm}

The algorithm is accelerated by exploiting an observation due to Minoux~\cite{minoux1978accelerated} that submodularity itself enables a substantial speedup. By the diminishing-returns property (Definition~\ref{def:submodularity}), the marginal gain of any test is non-increasing as the selected set grows. A marginal gain computed at an earlier iteration is therefore a valid upper bound on its value at the current iteration. \textit{SubmodTSO-greedy} algorithm  maintains the test cases in a max-heap keyed by their marginal gains, which may be stale, and re-evaluates a test only when it reaches the top of the heap. If the test still has the largest gain after re-evaluation, it is selected; otherwise its updated gain is reinserted and the next candidate is examined. \textit{The final set returned by our algorithm constitutes the solution to TSM problem. At the same time, the greedy selection order naturally defines a ranking of the selected test cases, providing a solution to the TCP problem at no additional computational cost.} Thus, a single optimization procedure yields solutions to both TSM and TCP.

The greedy algorithm requires $O(n^2)$ objective evaluations in the worst case. However, empirical studies have shown that the lazy greedy algorithm performs only $O(n\log n)$ evaluations on average for facility location and related submodular objectives \cite{minoux1978accelerated, leskovec2007cost}. The total runtime also depends on the cost of evaluating the objective function. For the facility location objective (Definition \ref{eq:fl}), each evaluation updates the nearest-selected similarity for every test case, requiring $O(n)$ time. For the graph cut objective (Definition \ref{eq:gc}), each evaluation updates two similarity aggregates, also in $O(n)$ time. For the log-determinant objective (Definition \ref{eq:ld})), each evaluation updates the determinant incrementally using a Cholesky factorization, requiring $O(|S|^{2})$ time, where $|S|$ denotes the size of the current selected set. The log-determinant objective is therefore the most expensive member of the family, a cost intrinsic to its volumetric formulation rather than to the algorithm.

Finally, it has been proven~\cite{minoux1978accelerated, nemhauser1978analysis} that maximizing a monotone submodular function subject to cardinality constraint with a greedy algorithm produces a $(1-1/e)$-approximation ratio. This approximation ratio is the best achievable unless $P=NP$. 

We therefore provide a unified solution for regression testing optimization problems by maximizing diversity-enforcing monotone submodular functions, presenting an algorithm with strong theoretical guarantees.

\section{Empirical Evaluation}
\label{sec:experiment}

We evaluate \textit{SubmodTSO} on TCP and TSM tasks. For TSM, we consider three reduction budgets: 25\%, 50\%, and 75\% of the original test suite. Both tasks use the same objectives, the same greedy algorithm (Algorithm~\ref{alg:lazy_greedy}), and the same test representation. They differ only in the stopping criterion of the greedy selection process and in the evaluation metrics: TSM terminates once the target budget is reached, whereas TCP continues until all test cases have been ranked.

\vspace*{-10pt}
\subsection{Research Questions}
\label{sec:rqs}

We address the following research questions (RQs):

\noindent \textbf{RQ1 (Representation).} Which combination of code embedding model and similarity measure yields the best performance for \textit{SubmodTSO}?

In our setup, we use large language models trained on code to (code-embedding models) to convert the test cases to numerical representation (vectors) in an embedding space. We use four models: CodeBERT~\cite{feng2020codebert}, GraphCodeBERT~\cite{guo2021graphcodebert}, StarEncoder~\cite{li2023starcoder} and UniXcoder~\cite{guo2022unixcoder} which were used in ~\cite{pan2024ltm}. Each model is set to 768 tokens and any extra tokens are truncated and discarded. We then use cosine similarity (Eqn~\ref{eqn:cosine}) and Euclidean similarity (Eqn~\ref{eqn:euclidean}) metrics to create a similarity matrix for each test suite.  Answering RQ1 will help us identify which setup is best suited for \textit{SubmodTSO}.

\begin{equation}
\label{eqn:cosine}
\mathrm{sim}_{\cos}(\mathbf{t}_1, \mathbf{t}_2)
  = \frac{\mathbf{t}_1 \cdot \mathbf{t}_2}
         {\lVert \mathbf{t}_1 \rVert \, \lVert \mathbf{t}_2 \rVert}.
\end{equation}

\begin{equation}
\label{eqn:euclidean}
\mathrm{sim}_{\mathrm{euc}}(\mathbf{t}_1, \mathbf{t}_2)
  = \frac{1}{1 + \lVert \mathbf{t}_1 - \mathbf{t}_2 \rVert_2}.
\end{equation}

\vspace{0.3cm}

\noindent \textbf{RQ2 (Test Suite Minimization).} How does \textit{SubmodTSO} compare with state-of-the-art TSM techniques?

The goal of TSM is to reduce the size of the test suite while keeping a high fault detection effectiveness. The effectiveness is measured using fault detection rate (FDR). Further, the proposed technique should be efficient and should not introduce unreasonable time overhead.

\vspace{0.2cm}

\noindent \textbf{RQ2.1:} What is the fault detection rate of \textit{SubmodTSO} compare with state-of-the-art test suite minimization techniques?

To answer RQ2.1, we adopt the FDR metric from Pan et al.~\cite{pan2024ltm}. The FDR is the proportion of faulty versions for which the minimized suite retains at least one failing test. For a project with $m$ versions and binary per-version detection $\sigma_i = \{0,1\}$,
\begin{equation}
\label{eqn:fdr}
\mathit{FDR} = \frac{1}{m} \sum_{i=1}^{m} \sigma_i.
\end{equation}


\noindent \textbf{RQ2.2:} How long does \textit{SubmodTSO} take to select a test suite subset for a given budget, and how does its runtime compare with state-of-the-art approaches?

In this paper, we focus on the minimization time (MT) since the baseline we compared to shared the same embedding methods and similarity matrices. We also evaluate the scalability of the competing techniques.

\vspace{0.3cm}

\noindent \textbf{RQ3 (Test Case Prioritization).} How does \textit{SubmodTSO} compare with state-of-the-art test case prioritization techniques?

The goal of TCP is to maximize early fault detection by executing fault-revealing test cases as early as possible. The metric used is the average percentage of fault detected (see Eqn~\ref{eq:apfd}) which not only show which faults were detected but also how early the faults were detected. 

\vspace{0.2cm}

\noindent \textbf{RQ3.1:} How fast does a test suite prioritized using \textit{SubmodTSO} detect faults compared to the state-of-the-art test case prioritization methods?

\vspace{0.2cm}

\noindent \textbf{RQ3.2:} How long does \textit{SubmodTSO} take to prioritize a test suite compared with the state-of-the-art test case prioritization methods?

\vspace*{-10pt}
\subsection{Baselines}\label{sec:baselines}
We compare \textit{SubmodTSO} against LTM~\cite{pan2024ltm} for test case minimization and FAST~\cite{miranda2018fast} for test case prioritization.

\paragraph*{TSM baseline}
For test suite minimization, we compare SubmodTSO against LTM ~\cite{pan2024ltm}, the current state-of-the-art black-box similarity-based TSM technique. LTM searches for a subset using a genetic algorithm, so the comparison directly contrasts submodular and search-based optimization. Pan et al.~\cite{pan2024ltm} showed that LTM and its predecessor ATM~\cite{pan2023atm} outperform earlier black-box techniques such as FAST-R~\cite{cruciani2019scalable}. Moreover, both LTM and \textit{SubmodTSO} operate on embedding-based similarity information, enabling a direct comparison. LTM therefore represents the most relevant black-box baseline for this task.

\paragraph*{TCP baseline}
For test case prioritization, we compare SubmodTSO against the FAST family of diversity-based prioritization techniques ~\cite{miranda2018fast}, specifically the black-box variants FAST-pw, FAST-all, FAST-log, FAST-sqrt, and FAST-one. FAST is the appropriate baseline because it explicitly targets scalability for large test suites, provides black-box variants that match the assumptions of \textit{SubmodTSO}, been validated on standard benchmarks and it attains strong efficiency with competitive effectiveness relative to earlier diversity-based TCP. FAST also outperformed several string-based similarity methods, allowing us to focus our evaluation on embedding-based approaches; improvements over FAST would therefore indirectly establish improvements over these earlier techniques. Several recent TCP methods rely on information that is unavailable in a strictly black-box setting: AGA~\cite{li2021aga} requires white-box coverage data, reinforcement-learning approaches~\cite{spieker2017reinforcement} require execution feedback, and genetic approaches~\cite{dinucci2020test} require historical failure data. A recent survey further reports that most learning-based TCP methods depend on features beyond the test code itself~\cite{pan2022test}. We therefore restrict our TCP comparison to the black-box variants of FAST.

\vspace*{-10pt}
\subsection{Study Subjects}
\label{sec:benchmark}

All experiments are conducted using Defects4J (version~2.0)~\cite{just2014defects4j}, a benchmark of real, reproducible faults extracted from open-source Java projects. Each faulty version contains a single fault and a test suite with at least one failing test, and Defects4J provides automatic traceability between failing tests and the underlying fault~\cite{pan2024ltm}. We use two subject sets drawn from Defects4J, one per task, each following method used by the baseline for that task to create their benchmark.

\begin{table}[ht]
    \centering
    \small
    \caption{Defects4J projects. \#Vers.\ is the number of faulty versions; Avg.\ TC is the average number of test cases per version. The 6~projects marked $\dagger$ are also used for test case prioritization (see Section~\ref{sec:benchmark}).}
    \label{tab:subjects}
    \begin{tabularx}{\columnwidth}{lXXXX}
        \hline
        \textbf{Project} &
        \textbf{Size} &
        \textbf{\#Vers.} &
        \textbf{Avg.\ TC} &
        \textbf{Test Size}\\
         & \textbf{(KLoC)} & \textbf{(Faults)} & & \textbf{(KLoC)}\\
        \hline
        Chart$^{\dagger}$           & 92  & 26  & 1{,}817 & 41  \\
        Cli                         & 2   & 39  & 256     & 4   \\
        Codec                       & 9   & 18  & 413     & 15  \\
        Collections                 & 30  & 4   & 1{,}040 & 38  \\
        Compress                    & 45  & 47  & 404     & 29  \\
        Csv                         & 2   & 16  & 193     & 7   \\
        Gson                        & 9   & 18  & 984     & 20  \\
        JacksonCore                 & 31  & 26  & 356     & 45  \\
        JacksonDatabind             & 74  & 112 & 1{,}814 & 72  \\
        JacksonXml                  & 6   & 6   & 152     & 10  \\
        Jsoup                       & 14  & 93  & 494     & 13  \\
        JxPath                      & 20  & 22  & 250     & 6   \\
        Lang$^{\dagger}$            & 30  & 64  & 1{,}796 & 61  \\
        Math$^{\dagger}$            & 71  & 106 & 2{,}078 & 73  \\
        Mockito$^{\dagger}$         & 21  & 38  & 1{,}182 & 36  \\
        Time$^{\dagger}$            & 30  & 26  & 3{,}918 & 56  \\
        Closure$^{\dagger}$         & 179 & 174 & 7{,}308 & 253 \\
        \hline
    \end{tabularx}
\end{table}
\noindent
{\bf TSM subjects.} The TSM evaluation benchmark was created by Pan et al.~\cite{pan2023atm}. Each Defects4J faulty version is treated as an independent subject where each version's full test suite serves as input to minimization, and the minimized suite is scored by whether it retains at least one test method that fails on the version's fault. The per-project fault detection rate is the proportion of versions in which the minimized suite detects the fault. Pan et al.~\cite{pan2023atm} applied this protocol to 16~Defects4J projects (661~fault versions), excluding Closure because its test suites exceeded the scalability limits of their approach. The same benchmark was used in~\cite{pan2024ltm} with the addition of Closure to test scalability. We adopt the 16~projects from~\cite{pan2023atm} and ignore Closure because it doesn't scale well on LTM causing long running time. 

\vspace*{3pt}
\noindent
{\bf TCP subjects.} The TCP evaluation benchmark was created Miranda et al.~\cite{miranda2018fast}. For each project, the test suite is extracted from the project's earliest Defects4J version and held fixed. Fault-detection effectiveness is then measured by how early this fixed suite exposes faults across subsequent single-fault versions. Because Defects4J versions are numbered chronologically, some later versions introduce faults that can only be exposed by test cases absent from the earliest suite. The procedure therefore retains only the consecutive versions $V_1$ through $V_{n-1}$, where $V_n$ is the first version whose fault the reference suite cannot trigger. For projects in which the reference suite triggers every fault (e.g., JFreeChart and Joda-Time in the original FAST study), all versions are retained. Miranda et al.~\cite{miranda2018fast} applied this procedure to five Java projects---Closure, Commons~Lang, Commons~Math, JFreeChart, and Joda-Time. We apply the same extraction procedure to Mockito whose reference test suite triggers faults across all retained versions. The resulting TCP dataset comprises 6~projects and 288~fault versions (Table~\ref{tab:subjects}).

\vspace*{-10pt}
\subsection{Experimental Procedure}
\label{sec:procedure}

In all experiments, the \textit{SubmodTSO} objectives are optimized using the greedy algorithm described in Algorithm ~\ref{alg:lazy_greedy}. For TSM, the algorithm runs until the budget $k$ is reached and returns the selected subset. For TCP, the algorithm continues until all tests have been selected and returns the selection sequence as the prioritized order.  Also, the \textit{SubmodTSO-greedy} algorithm returns the same sequence or subset every time because it is deterministic. 

\subsubsection{Execution Environment}
\label{sec:environment}

All experiments run on a single workstation with an AMD Ryzen Threadripper PRO 5955WX (16~cores, 32~threads), 128\,GB of RAM, and an NVIDIA RTX A5500 (24\,GB). The software stack is Ubuntu~22.04.5~LTS and Python~3.12. We re-ran the LTM baseline on this hardware rather than reusing the timings reported by Pan et al.~\cite{pan2024ltm}, which were obtained on a different cluster, so that all reported times are comparable. Embedding extraction uses the GPU and is reported separately; all selection-time measurements use CPU time. 

\subsubsection{Reproducibility.}
Our implementation, experimental scripts, and results are publicly available~\cite{tmb2026submodgit}. Due to storage constraints (over 250\,GB), the raw similarity matrices and embeddings are available on request.

\section{Results}
\label{sec:results}

\subsection{RQ1: Representation}
\label{sec:rq1}

RQ1 fixes the test representation used by every later experiment. We compare four pretrained code language models---CodeBERT~\cite{feng2020codebert}, GraphCodeBERT~\cite{guo2021graphcodebert}, StarEncoder~\cite{li2023starcoder} and UniXcoder~\cite{guo2022unixcoder}---each under cosine and Euclidean similarity measures. 

\begin{figure*}[t]
\centering
\includegraphics[width=0.8\textwidth]{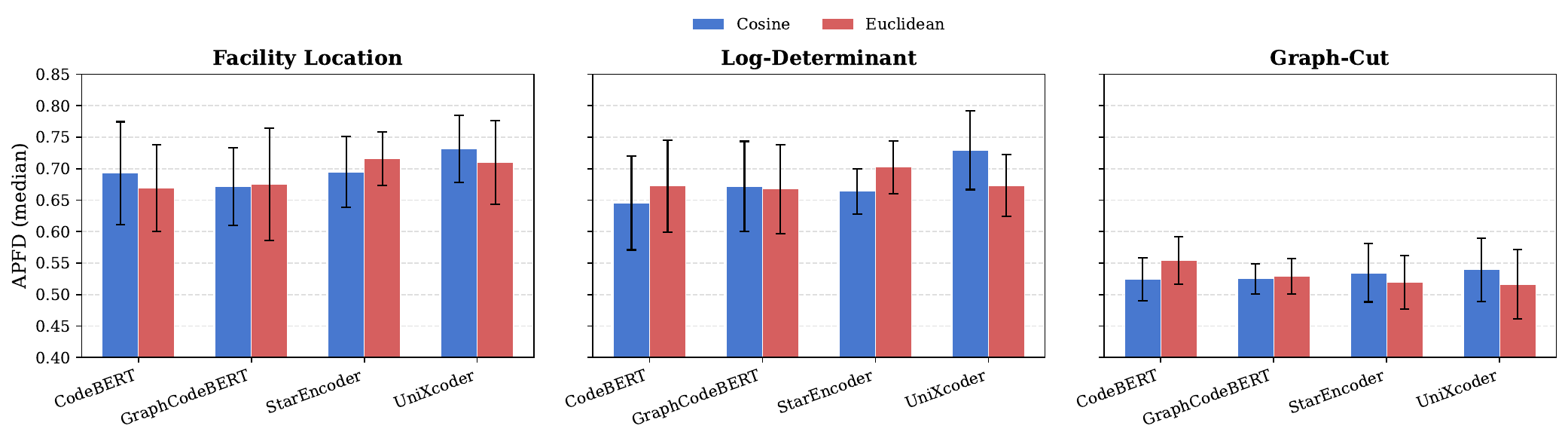}\\
\includegraphics[width=0.8\textwidth]{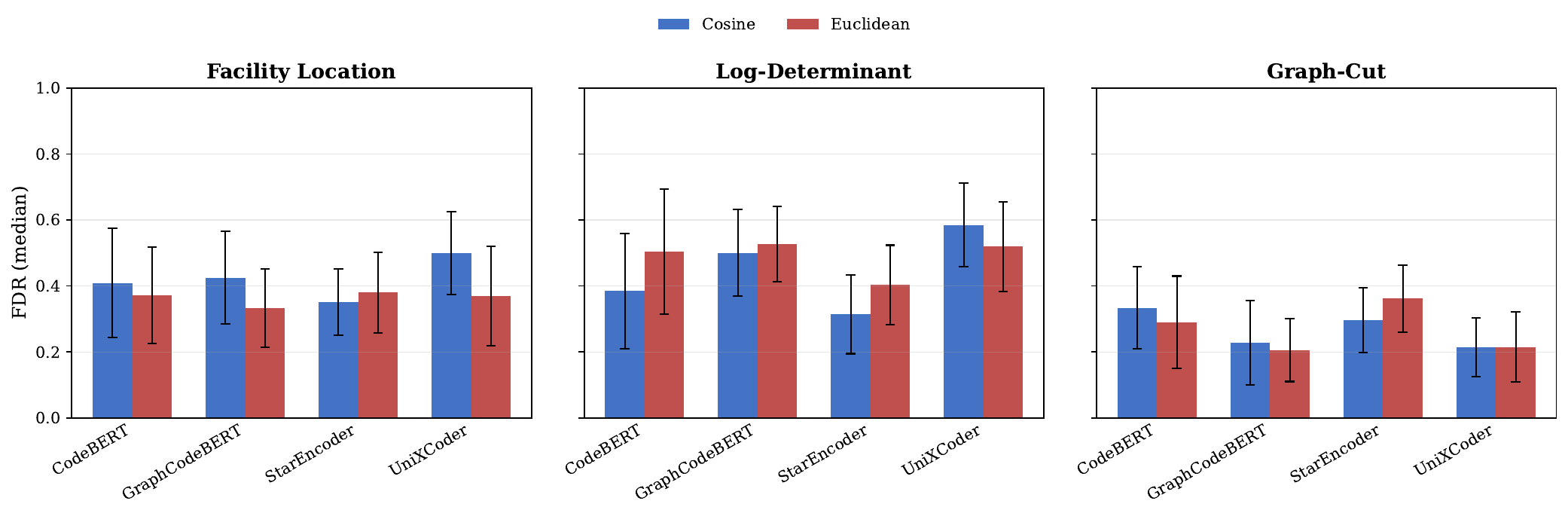}
\caption{(\textbf{RQ1}) Median APFD for test case prioritization (top) and median FDR for test suite minimization at a 25\% budget (bottom), across four embedding models and three submodular objectives. Error bars indicate interquartile range. UniXcoder with cosine similarity achieves the highest APFD and FDR under Facility Location and Log-Determinant; under Graph-Cut, all configurations perform comparably.}
\label{fig:RQ1}
\vspace*{-8pt}
\end{figure*}

Figure~\ref{fig:RQ1} shows that UniXcoder yields the most effective representation, and cosine similarity outperforms the normalized Euclidean measure across all three objective functions for TCP. The advantage of cosine similarity is consistent with the geometry of code embeddings. The directional structure in the embedding space carries more functional signal than absolute magnitude, so an angular measure separates functionally distinct tests more sharply. This finding also matches the configuration adopted by Pan et al.~\cite{pan2024ltm} for TSM, which provides independent corroboration on a related task. In our subsequent experiments, we report the values of \textit{SubmodTSO} using embeddings from UniXcoder and similarity matrix created using cosine similarity.

\noindent \textbf{Answer to RQ1}: The UniXcoder model with cosine similarity gives the most effective test representation for \textit{SubmodTSO} on both tasks. All subsequent experiments use this configuration with test cases encoded utilizing the pretrained 768-dimensional UniXcoder model, and the similarity matrix computed with cosine similarity (Eqn~\ref{eqn:cosine}).

\vspace*{-10pt}
\subsection{RQ2: Test Suite Minimization}
\label{sec:rq2}

Following the experimental setting in ~\cite{pan2024ltm}, we evaluate \textit{SubmodTSO} under three budgets: 25\%, 50\% and 75\%. 

\noindent \textbf{RQ2.1.} Tables~\ref{tab:fdr} reports the fault detection rate (FDR) of the various \textit{SubmodTSO} objectives, Facility Location (FL), Log-determinant (LD) and Graph Cut (GC), compared against LTM across all 16~projects at each budget level. Facility location and log-determinant both achieve FDR competitive with LTM. At the 25\% budget, log-determinant holds a slight edge (median FDR 0.58 vs.\ LTM's 0.57), while facility location trails (0.50). At the 50\% budget, facility location matches or exceeds LTM on 10 of 16~projects (median 0.88 vs.\ 0.84); log-determinant is comparable (median 0.83). At the 75\% budget, both submodular objectives approach ceiling performance and exceed LTM's median (0.95 and 0.96 vs.\ 0.94). Graph-cut performs substantially worse than LTM at every budget (median FDR 0.21, 0.48, and 0.71 at the three budgets), confirming that a diversity-only objective without a quality component is insufficient for fault detection.

\noindent \textbf{RQ2.2.} Table~\ref{tab:mt} reports minimization time for the three submodular objectives and LTM across all 16~projects at each budget level. All three submodular objectives are substantially faster than LTM. Facility location is fastest running about 12--26 times faster than LTM with a median time of 0.60--0.74\,s across budgets. Log-determinant is slower than facility location (median 1.43--2.64\,s) but remains 5--7 times faster than LTM. On \textit{Time}, the largest test suite in the benchmark, facility location completes minimization in under 7\,s at the 75\% budget, whereas LTM requires over 778\,s. This difference arises because greedy submodular maximization performs a single forward pass, while LTM's genetic algorithm requires repeated population-level fitness evaluations across multiple generations.

\noindent \textbf{Answer to RQ2:} Facility location and log-determinant match or outperform LTM in fault detection rate while running 12--26$\times$ and 5--7$\times$ faster, respectively. Graph-cut however, has worse FDR than LTM but relatively faster. Facility location offers the best effectiveness-efficiency trade-off with FDR comparable to log-determinant at 2--4$\times$ lower minimization time, and FDR comparable to LTM at 12--26$\times$ lower cost.

\begin{table*}[htbp]
\centering
\caption{FDR for \textit{SubmodTSO} (Facility Location vs Log-Determinant vs Graph-Cut) vs LTM (LTM values report mean~$\pm$~std over 10 runs).}
\label{tab:fdr}
\resizebox{0.95\textwidth}{!}{%
\begin{tabular}{l rrrr rrrr rrrr}
\toprule
 & \multicolumn{4}{c}{\textbf{25\%}} & \multicolumn{4}{c}{\textbf{50\%}} & \multicolumn{4}{c}{\textbf{75\%}} \\
\cmidrule(lr){2-5} \cmidrule(lr){6-9} \cmidrule(lr){10-13}
\textbf{Project} & FL & Log-Det & GC & LTM & FL & Log-Det & GC & LTM & FL & Log-Det & GC & LTM \\
\midrule
Chart           & \textbf{0.62} & \textbf{0.62} & 0.31 & $0.57 \pm 0.07$ & \textbf{0.96} & 0.92 & 0.54 & $0.86 \pm 0.09$ & \textbf{1.00} & \textbf{1.00} & 0.69 & $0.94 \pm 0.04$ \\
Cli             & 0.51 & \textbf{0.56} & 0.21 & $0.54 \pm 0.06$ & \textbf{0.85} & 0.82 & 0.49 & $0.80 \pm 0.03$ & \textbf{0.95} & \textbf{0.95} & 0.74 & $\mathbf{0.95 \pm 0.02}$ \\
Codec           & 0.50 & \textbf{0.61} & 0.22 & $0.56 \pm 0.10$ & 0.94 & \textbf{1.00} & 0.67 & $0.83 \pm 0.07$ & \textbf{1.00} & \textbf{1.00} & 0.72 & $0.93 \pm 0.05$ \\
Collections     & 0.50 & \textbf{0.75} & 0.00 & $0.57 \pm 0.24$ & \textbf{1.00} & \textbf{1.00} & 0.25 & $0.97 \pm 0.08$ & \textbf{1.00} & \textbf{1.00} & 0.50 & $\mathbf{1.00 \pm 0.00}$ \\
Compress        & 0.30 & 0.38 & 0.28 & $\mathbf{0.53 \pm 0.05}$ & 0.79 & 0.81 & 0.55 & $\mathbf{0.89 \pm 0.02}$ & 0.96 & \textbf{0.98} & 0.77 & $0.97 \pm 0.02$ \\
Csv             & 0.56 & 0.44 & 0.38 & $\mathbf{0.59 \pm 0.07}$ & \textbf{0.88} & 0.81 & 0.56 & $0.86 \pm 0.06$ & \textbf{1.00} & 0.88 & 0.88 & $0.92 \pm 0.05$ \\
Gson            & 0.44 & \textbf{0.61} & 0.17 & $0.58 \pm 0.14$ & \textbf{0.89} & 0.83 & 0.39 & $0.82 \pm 0.05$ & \textbf{0.94} & \textbf{0.94} & 0.61 & $0.90 \pm 0.05$ \\
JacksonCore     & \textbf{0.54} & 0.38 & 0.27 & $0.46 \pm 0.07$ & \textbf{0.81} & 0.77 & 0.54 & $0.72 \pm 0.05$ & \textbf{0.92} & \textbf{0.92} & 0.81 & $0.88 \pm 0.06$ \\
JacksonDatabind & 0.35 & \textbf{0.50} & 0.13 & $0.47 \pm 0.03$ & 0.75 & 0.77 & 0.35 & $\mathbf{0.77 \pm 0.04}$ & 0.92 & \textbf{0.95} & 0.65 & $0.92 \pm 0.02$ \\
JacksonXml      & 0.33 & 0.33 & 0.17 & $\mathbf{0.65 \pm 0.09}$ & \textbf{0.83} & \textbf{0.83} & 0.17 & $0.78 \pm 0.11$ & 0.83 & 0.83 & 0.67 & $\mathbf{0.94 \pm 0.08}$ \\
Jsoup           & 0.28 & 0.42 & 0.19 & $\mathbf{0.49 \pm 0.03}$ & 0.72 & \textbf{0.80} & 0.47 & $0.79 \pm 0.04$ & 0.87 & \textbf{0.98} & 0.80 & $0.93 \pm 0.02$ \\
JxPath          & 0.50 & \textbf{0.68} & 0.14 & $0.60 \pm 0.11$ & 0.91 & \textbf{0.95} & 0.23 & $0.94 \pm 0.02$ & \textbf{1.00} & \textbf{1.00} & 0.36 & $0.96 \pm 0.03$ \\
Lang            & 0.58 & \textbf{0.72} & 0.16 & $0.65 \pm 0.04$ & \textbf{0.95} & 0.92 & 0.31 & $0.90 \pm 0.02$ & \textbf{1.00} & \textbf{1.00} & 0.53 & $0.96 \pm 0.02$ \\
Math            & 0.41 & 0.50 & 0.23 & $\mathbf{0.56 \pm 0.04}$ & 0.81 & 0.78 & 0.54 & $\mathbf{0.82 \pm 0.03}$ & \textbf{0.93} & 0.92 & 0.79 & $0.93 \pm 0.02$ \\
Mockito         & 0.58 & 0.61 & 0.34 & $\mathbf{0.62 \pm 0.04}$ & 0.89 & 0.89 & 0.61 & $\mathbf{0.91 \pm 0.04}$ & \textbf{1.00} & 0.92 & 0.79 & $0.97 \pm 0.01$ \\
Time            & \textbf{0.77} & 0.69 & 0.27 & $0.70 \pm 0.06$ & 0.92 & \textbf{0.96} & 0.42 & $0.86 \pm 0.06$ & 0.92 & \textbf{1.00} & 0.65 & $0.95 \pm 0.04$ \\
\midrule
\multicolumn{13}{l}{\textit{Statistics}} \\
\midrule
Min             & 0.28 & 0.33 & 0.00 & $\mathbf{0.46 \pm 0.03}$ & 0.72 & \textbf{0.77} & 0.17 & $0.72 \pm 0.02$ & 0.83 & 0.83 & 0.36 & $\mathbf{0.88 \pm 0.00}$ \\
25\% Quantile   & 0.39 & 0.43 & 0.16 & $\mathbf{0.54 \pm 0.04}$ & \textbf{0.81} & 0.81 & 0.34 & $0.80 \pm 0.03$ & 0.92 & 0.92 & 0.64 & $\mathbf{0.92 \pm 0.02}$ \\
Mean            & 0.49 & 0.55 & 0.22 & $\mathbf{0.57 \pm 0.08}$ & \textbf{0.87} & 0.87 & 0.44 & $0.84 \pm 0.05$ & 0.95 & \textbf{0.95} & 0.69 & $0.94 \pm 0.03$ \\
Median          & 0.50 & \textbf{0.58} & 0.21 & $0.57 \pm 0.07$ & \textbf{0.88} & 0.83 & 0.48 & $0.84 \pm 0.04$ & 0.95 & \textbf{0.96} & 0.71 & $0.94 \pm 0.02$ \\
75\% Quantile   & 0.57 & \textbf{0.63} & 0.27 & $0.60 \pm 0.10$ & 0.93 & \textbf{0.93} & 0.54 & $0.89 \pm 0.06$ & \textbf{1.00} & \textbf{1.00} & 0.79 & $0.96 \pm 0.05$ \\
Max             & \textbf{0.77} & 0.75 & 0.38 & $0.70 \pm 0.24$ & \textbf{1.00} & \textbf{1.00} & 0.67 & $0.97 \pm 0.11$ & \textbf{1.00} & \textbf{1.00} & 0.88 & $\mathbf{1.00 \pm 0.08}$ \\
\bottomrule
\end{tabular}%
}
\end{table*}

\begin{table*}[htbp]
\centering
\caption{Minimization Time (seconds) for \textit{SubmodTSO} (Facility Location vs Log-Determinant vs Graph-Cut) vs LTM (LTM values report mean~$\pm$~std over 10 runs).}
\label{tab:mt}
\resizebox{\textwidth}{!}{%
\begin{tabular}{l rrrr rrrr rrrr}
\toprule
 & \multicolumn{4}{c}{\textbf{25\%}} & \multicolumn{4}{c}{\textbf{50\%}} & \multicolumn{4}{c}{\textbf{75\%}} \\
\cmidrule(lr){2-5} \cmidrule(lr){6-9} \cmidrule(lr){10-13}
\textbf{Project} & FL & Log-Det & GC & LTM & FL & Log-Det & GC & LTM & FL & Log-Det & GC & LTM \\
\midrule
Chart           & 1.8086 & 5.3861 & \textbf{1.6739} & $20.5556 \pm 0.4399$  & \textbf{1.9639} & 7.3349 & 4.4063 & $66.1485 \pm 16.6118$ & \textbf{2.2118} & 10.1835 & 7.6599 & $130.0831 \pm 34.5135$ \\
Cli             & 0.1839 & 0.3859 & \textbf{0.1825} & $3.6206 \pm 0.1320$   & \textbf{0.1987} & 0.4980 & 0.3921 & $4.2751 \pm 0.1477$   & \textbf{0.2216} & 0.6642  & 0.6628 & $4.7080 \pm 0.2862$    \\
Codec           & 0.3277 & 0.7097 & \textbf{0.3205} & $4.9038 \pm 0.0992$   & \textbf{0.3582} & 0.9335 & 0.9383 & $6.1770 \pm 0.1406$   & \textbf{0.3938} & 1.1600  & 1.2839 & $7.6508 \pm 0.3714$    \\
Collections     & 0.9405 & 2.2818 & \textbf{0.9230} & $9.9827 \pm 0.6284$   & \textbf{1.0194} & 3.1698 & 3.1726 & $19.4433 \pm 1.2777$  & \textbf{1.1184} & 4.2139  & 3.1947 & $32.9333 \pm 7.6859$   \\
Compress        & \textbf{0.3044} & 0.6690 & 0.3882 & $4.7464 \pm 0.0851$   & \textbf{0.3397} & 0.9037 & 0.9368 & $6.3330 \pm 0.2164$   & \textbf{0.3790} & 1.1185  & 1.1864 & $7.5814 \pm 0.2446$    \\
Csv             & \textbf{0.1373} & 0.2533 & 0.1569 & $3.2315 \pm 0.0615$   & \textbf{0.1527} & 0.3467 & 0.2664 & $3.7558 \pm 0.1625$   & \textbf{0.1680} & 0.4219  & 0.3689 & $3.7113 \pm 0.1698$    \\
Gson            & \textbf{0.8490} & 2.0090 & 0.9341 & $9.5692 \pm 0.2913$   & \textbf{0.9483} & 3.0045 & 2.0209 & $17.3785 \pm 0.9622$  & \textbf{1.0347} & 3.8842  & 3.3127 & $29.4221 \pm 5.3373$   \\
JacksonCore     & 0.2598 & 0.5447 & \textbf{0.2353} & $4.3815 \pm 0.1296$   & \textbf{0.2948} & 0.7596 & 0.7338 & $5.8062 \pm 0.2507$   & \textbf{0.3198} & 0.9398  & 0.8086 & $6.1731 \pm 0.3658$    \\
JacksonDatabind & \textbf{1.6013} & 5.0964 & 11.6297 & $21.0913 \pm 0.3290$  & \textbf{1.7346} & 8.4330 & 24.7479 & $74.7382 \pm 15.1045$ & \textbf{1.9452} & 12.3840 & 29.8743 & $143.4979 \pm 36.2678$ \\
JacksonXml      & 0.1277 & 0.2113 & \textbf{0.1175} & $3.1022 \pm 0.1270$   & \textbf{0.1362} & 0.2966 & 0.5576 & $3.4397 \pm 0.2388$   & \textbf{0.1519} & 0.3437  & 0.2796 & $2.9214 \pm 0.1137$    \\
Jsoup           & 0.3507 & 0.8560 & \textbf{0.3059} & $5.3933 \pm 0.0724$   & \textbf{0.3947} & 1.0830 & 0.8315 & $7.8029 \pm 0.4834$   & \textbf{0.4388} & 1.4016  & 1.2475 & $9.4576 \pm 0.7305$    \\
JxPath          & 0.1694 & 0.3464 & \textbf{0.1681} & $3.6466 \pm 0.1000$   & \textbf{0.1899} & 0.4877 & 0.3417 & $4.1802 \pm 0.1707$   & \textbf{0.2143} & 0.5752  & 0.4816 & $4.2177 \pm 0.3191$    \\
Lang            & \textbf{1.6593} & 5.0454 & 1.7413 & $20.6220 \pm 0.2330$  & \textbf{1.9114} & 7.2431 & 4.3074 & $71.8324 \pm 19.3102$ & \textbf{2.1109} & 10.1617 & 6.8772 & $125.5785 \pm 30.8866$ \\
Math            & \textbf{2.0248} & 7.0211 & 2.4440 & $30.9201 \pm 0.4242$  & \textbf{2.3138} & 10.7130 & 6.4008 & $120.2468 \pm 26.7103$ & \textbf{2.6351} & 15.2338 & 11.5202 & $205.8838 \pm 38.0599$ \\
Mockito         & 0.9758 & 3.2619 & \textbf{0.8527} & $11.6743 \pm 0.2409$  & \textbf{1.0939} & 3.6578 & 2.4545 & $26.9936 \pm 4.6201$  & \textbf{1.2125} & 4.9162  & 3.3284 & $45.4537 \pm 7.9823$   \\
Time            & \textbf{4.8881} & 17.4089 & 5.2856 & $98.0244 \pm 1.3556$  & \textbf{5.9968} & 27.5399 & 14.2022 & $411.6609 \pm 90.1486$ & \textbf{6.9413} & 41.6686 & 26.7128 & $778.4147 \pm 113.3935$ \\
\midrule
\multicolumn{13}{l}{\textit{Statistics}} \\
\midrule
Min             & 0.1277 & 0.2113 & \textbf{0.1175} & $3.1022 \pm 0.0615$   & \textbf{0.1362} & 0.2966 & 0.2664 & $3.4397 \pm 0.1406$   & \textbf{0.1519} & 0.3437  & 0.2796 & $2.9214 \pm 0.1137$    \\
25\% Quantile   & 0.2408 & 0.5050 & \textbf{0.2221} & $4.1978 \pm 0.0998$   & \textbf{0.2708} & 0.6942 & 0.6897 & $5.4234 \pm 0.2050$   & \textbf{0.2952} & 0.8709  & 0.7722 & $5.8068 \pm 0.3109$    \\
Mean            & \textbf{1.0380} & 3.2179 & 1.7099 & $15.9666 \pm 0.2968$  & \textbf{1.1904} & 4.7753 & 4.1694 & $53.1383 \pm 11.0348$ & \textbf{1.3436} & 6.8294  & 6.1750 & $96.1055 \pm 17.2955$  \\
Median          & \textbf{0.5998} & 1.4325 & 0.6204 & $7.4813 \pm 0.1825$   & \textbf{0.6715} & 2.0438 & 1.4796 & $12.5907 \pm 0.7228$  & \textbf{0.7368} & 2.6429  & 2.2393 & $19.4398 \pm 3.0339$   \\
75\% Quantile   & \textbf{1.6158} & 5.0581 & 1.6907 & $20.5722 \pm 0.3528$  & \textbf{1.7788} & 7.2660 & 4.3321 & $67.5695 \pm 15.4813$ & \textbf{1.9866} & 10.1671 & 7.0729 & $126.7047 \pm 31.7933$ \\
Max             & \textbf{4.8881} & 17.4089 & 11.6297 & $98.0244 \pm 1.3556$  & \textbf{5.9968} & 27.5399 & 24.7479 & $411.6609 \pm 90.1486$ & \textbf{6.9413} & 41.6686 & 29.8743 & $778.4147 \pm 113.3935$ \\
\bottomrule
\end{tabular}%
}
\end{table*}

\vspace*{-10pt}
\subsection{RQ3: Test Case Prioritization}
\label{sec:rq3}

\noindent \textbf{RQ3.1.} Table~\ref{tab:rq3} reports median APFD scores. Facility location and log-determinant significantly outperform FAST-log on all six Defects4J projects, raising APFD by 7--22 percentage points. Graph-cut, by contrast, performs significantly \emph{worse} than FAST-log on five of six projects, reducing APFD by 7--15 percentage points.

\noindent \textbf{RQ3.2.} Table~\ref{tab:rq3-time} reports median prioritization times.  FAST variants are orders of magnitude faster---FAST-all and FAST-sqrt prioritize entire suites in under 0.12\,s across all projects---but this speed comes at a substantial cost in fault detection. Among the submodular objectives, facility location offers the strongest trade-off between effectiveness and efficiency. Facility location matches log-determinant in APFD (median 0.7312 vs.\ 0.7292) while running 18 times faster (median 4.45\,s vs.\ 78.90\,s). Log-determinant and graph-cut require similar time (median 78.90\,s and 75.33\,s, respectively).

\noindent \textbf{Answer to RQ3:} \textit{SubmodTSO} with facility location and log-determinant objectives significantly outperforms all five FAST variants in APFD on all six Defects4J projects. Facility location matches log-determinant in effectiveness (median APFD 0.7312 vs.\ 0.7292) while running 18$\times$ faster. Although FAST variants are faster still, their APFD is 7--22 percentage points lower. Facility location therefore offers the best trade-off between fault detection and prioritization time.

\begin{table*}[ht]
\centering
\begin{minipage}{0.48\textwidth}
  \centering
  \captionof{table}{Median APFD for \textit{submodTSO} (Facility Location vs Log-Determinant vs Graph-Cut) vs FAST}
  \label{tab:rq3}
  \small
  \resizebox{\linewidth}{!}{%
  \begin{tabular}{l|ccc|ccccc}
  \toprule
   & \multicolumn{3}{c|}{\textit{submodTSO}} & \multicolumn{5}{c}{FAST} \\
  Project & FL & Log-Det & GC & pw & all & sqrt & log & one \\
  \midrule
  Chart   & 0.7263 & 0.7288 & 0.5360 & 0.6121 & 0.6594 & 0.5890 & 0.6367 & 0.5510 \\
  Closure & 0.7002 & 0.7120 & 0.5570 & 0.6196 & 0.6238 & 0.6210 & 0.6257 & 0.6218 \\
  Lang    & 0.7543 & 0.7417 & 0.4390 & 0.5052 & 0.6214 & 0.5212 & 0.5285 & 0.5630 \\
  Math    & 0.6224 & 0.6052 & 0.5427 & 0.5589 & 0.5592 & 0.5475 & 0.5482 & 0.5373 \\
  Mockito & 0.7362 & 0.7297 & 0.5946 & 0.6569 & 0.6579 & 0.6570 & 0.6637 & 0.6544 \\
  Time    & 0.7944 & 0.8180 & 0.4846 & 0.5927 & 0.6225 & 0.6539 & 0.6309 & 0.6191 \\
  \midrule
  Min     & \textbf{0.6224} & 0.6052 & 0.4390 & 0.5052 & 0.5592 & 0.5212 & 0.5285 & 0.5373 \\
  Median  & \textbf{0.7312} & 0.7292 & 0.5393 & 0.6024 & 0.6232 & 0.6050 & 0.6283 & 0.5911 \\
  Mean    & 0.7223 & \textbf{0.7226} & 0.5256 & 0.5909 & 0.6240 & 0.5983 & 0.6056 & 0.5911 \\
  Max     & 0.7944 & \textbf{0.8180} & 0.5946 & 0.6569 & 0.6594 & 0.6570 & 0.6637 & 0.6544 \\
  \bottomrule
  \end{tabular}
  }
\end{minipage}
\hfill
\begin{minipage}{0.48\textwidth}
  \centering
  \captionof{table}{Median Prior. Time (s) for \textit{submodTSO} (Facility Location vs Log-Determinant vs Graph-Cut) vs FAST}
  \label{tab:rq3-time}
  \small\resizebox{\linewidth}{!}{%
  \begin{tabular}{l|ccc|ccccc}
  \toprule
   & \multicolumn{3}{c|}{\textit{submodTSO}} & \multicolumn{5}{c}{FAST} \\
  Project & FL & Log-Det & GC & pw & all & sqrt & log & one \\
  \midrule
  Chart   & 3.4533  & 52.9605  & 61.2044  & 1.5031  & 0.0154 & 0.0430 & 0.0491 & 0.1545 \\
  Closure & 33.6711 & 366.3098 & 284.7381 & 21.1077 & 0.0480 & 0.1167 & 0.1851 & 1.1344 \\
  Lang    & 3.7071  & 62.4010  & 54.1276  & 1.5524  & 0.0274 & 0.0409 & 0.0474 & 0.1186 \\
  Math    & 5.1939  & 95.4018  & 89.4471  & 2.9538  & 0.0373 & 0.0579 & 0.0650 & 0.1773 \\
  Mockito & 1.8928  & 28.4462  & 27.1025  & 0.4947  & 0.0086 & 0.0230 & 0.0253 & 0.0556 \\
  Time    & 8.6140  & 141.9777 & 115.5686 & 5.0534  & 0.0254 & 0.0708 & 0.0779 & 0.3165 \\
  \midrule
  Min     & 1.8928  & 28.4462  & 27.1025  & 0.4947  & \textbf{0.0086} & 0.0230 & 0.0253 & 0.0556 \\
  Median  & 4.4505  & 78.9014  & 75.3257  & 2.2531  & \textbf{0.0264} & 0.0504 & 0.0570 & 0.1659 \\
  Mean    & 9.4221  & 124.5828 & 105.3647 & 5.4442  & \textbf{0.0270} & 0.0587 & 0.0750 & 0.3262 \\
  Max     & 33.6711 & 366.3098 & 284.7381 & 21.1077 & \textbf{0.0480} & 0.1167 & 0.1851 & 1.1344 \\
  \bottomrule
  \end{tabular}
  }
\end{minipage}
\end{table*}

\section{Discussion}\label{sec:discussion}

\begin{figure*}[h]
\centering
\includegraphics[width=0.8\textwidth]{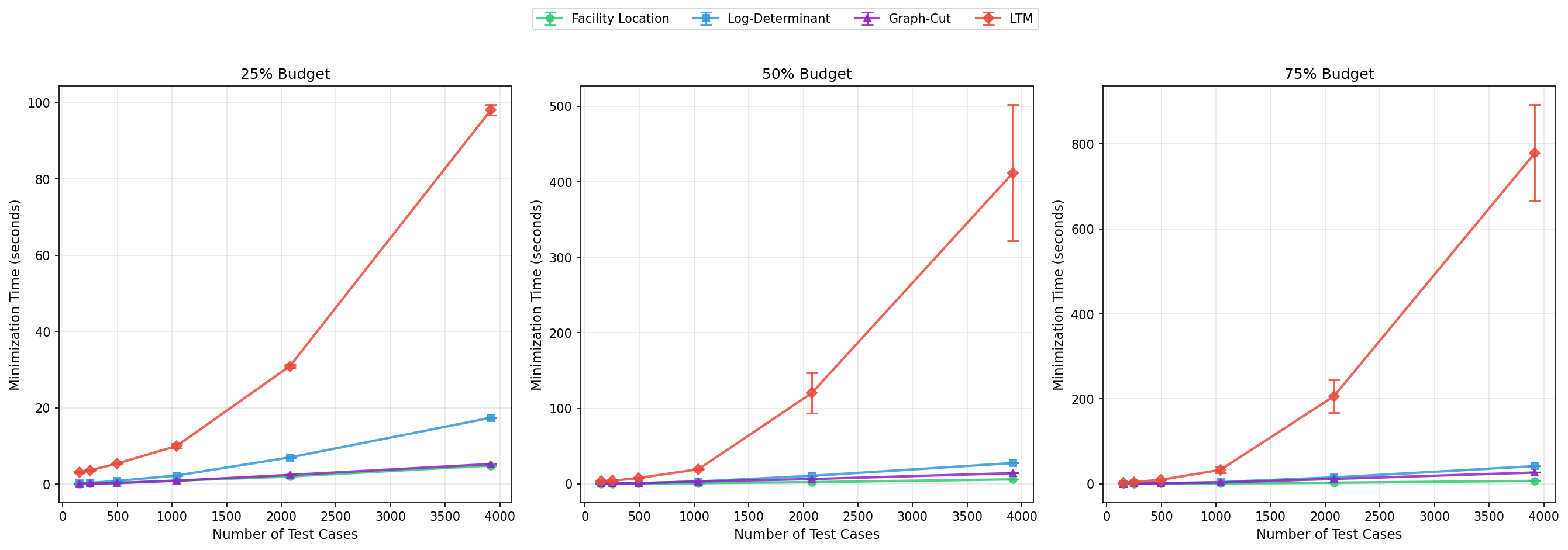}
\caption{Selection time (seconds) as a function of test-suite size for three budget levels (25\%, 50\%, 75\%). Each point corresponds to one Defects4J project; error bars denote variance across versions. Facility location, graph-cut, and log-determinant remain near the horizontal axis at all scales, whereas LTM grows super-linearly with both suite size and budget.}
\vspace*{-8pt}
\label{fig:scalability}
\end{figure*}

\subsection{Submodular Optimization Balances Effectiveness and Efficiency Better Than Search- and Hashing-Based Methods}
\textit{SubmodTSO} achieves a stronger effectiveness-efficiency balance than the state-of-the-art baselines on both tasks. For minimization, Facility Location completes subset selection in under 7 seconds on every project in the 16-project benchmark, whereas \textit{LTM} requires $778.41$ seconds on \textit{Time} (3,918 test cases) at the 75\% budget while matching or exceeding \textit{LTM} in fault detection rate. For prioritization, facility location and log-determinant raise APFD by 7--22 percentage points over the strongest FAST variant at a median prioritization time of 4.45\,s and 78.90\,s respectively. While FAST variants are faster, they trade off fault detection to achieve that speed. Further, Figure~\ref{fig:scalability} shows that \textit{SubmodTSO} scales linearly with test suite size and budget size whereas LTM scales is super-linearly. Because the \textit{SubmodTSO-greedy} algorithm performs fewer computations, even the Log-Determinant function which is the most expensive function among the submodular objectives scales well compared to the the genetic algorithm in LTM.

\vspace*{-5pt}
\subsection{The Choice of Objective Function Matters}
When fault detection is paramount and the suite is moderately sized, Log-Determinant is the best submodular function for both test suite minimization and test case prioritization. The Log-Determinant function achieves the highest median FDR at 25\% and APFD of any method evaluated while remaining faster than \textit{LTM} on average. When minimization time is the binding constraint or test suites are large, \textit{Facility location} is preferable, because its near-linear scaling dominates. Taken together, these results suggest that submodular optimization is not merely a theoretically motivated alternative to existing black-box techniques but a practically superior one at the scale of modern industrial test suites. Among all the tested submodular functions, the graph cut function which includes a penalty factor to reduce redundancy performs worst. This goes to show that directly penalizing redundancy does not lead to better performance. It is essential to use functions that inherently models diversity rather than penalize redundancy.

\vspace*{-10pt}
\subsection{Budget Size Dominates Test Suite Size in Determining Fault Detection}
\begin{figure*}[ht]
    \centering
    \includegraphics[width=0.85\linewidth]{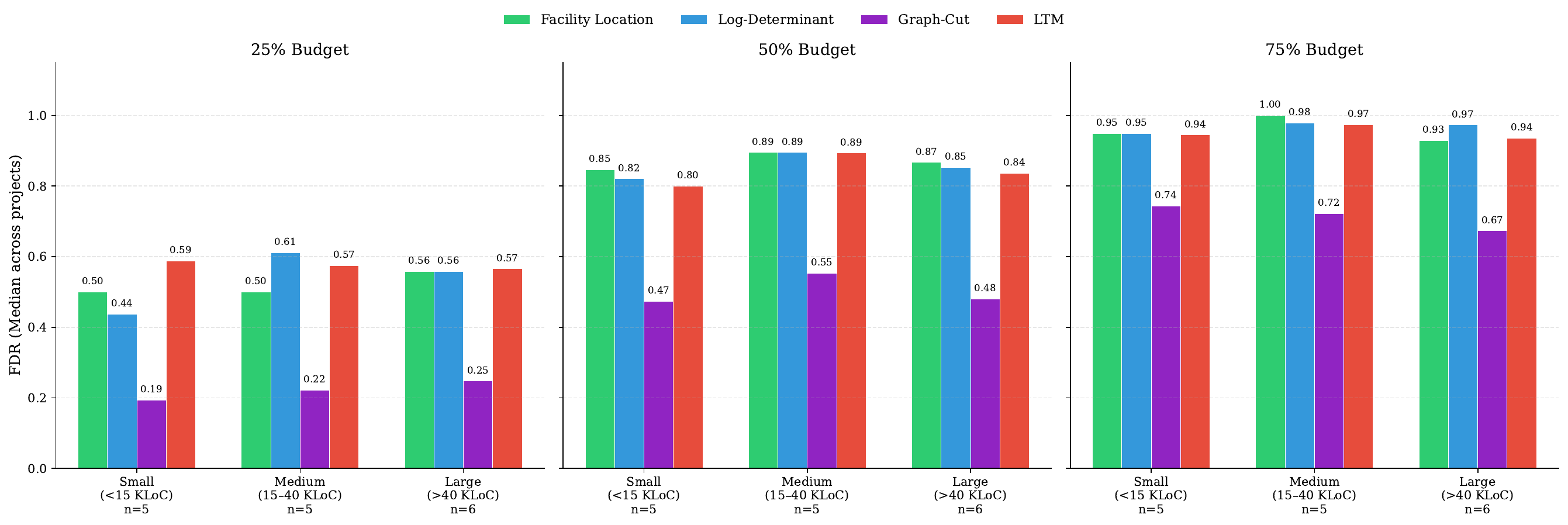}
    \caption{Median Fault Detection Rate (FDR) across projects, grouped by test suite size (small: $<$15 KLoC, n=5; medium: 15–40 KLoC, n=5; large: $>$40 KLoC, n=6) at 25\%, 50\%, and 75\% budget levels. Budget size, rather than test suite size, is the dominant factor influencing FDR across all four methods.}
    \label{fig:fdr_size}
\end{figure*}

\vspace*{-2pt}
Figure~\ref{fig:fdr_size} presents median FDR across projects grouped by test suite size at each budget level: small ($<$15~KLoC, $n$=5), medium (15--40~KLoC, $n$=5), and large ($>$40~KLoC, $n$=6). The dominant pattern is that budget size, not test suite size, determines FDR. Across all three size bands, median FDR rises sharply from 0.50--0.61 at 25\% to 0.85--0.89 at 50\%, then more modestly to 0.93--1.00 at 75\% for facility location and log-determinant. Within any fixed budget, variation across size bands is small, indicating that the submodular objectives generalize across suite sizes. The diminishing marginal gain from 50\% to 75\% suggests that a 50\% budget captures most of the fault detection benefit, allowing practitioners to retain half the suite while still detecting the majority of faults. Beyond this threshold, additional diversity yields progressively fewer new faults, suggesting that execution feedback such as historical failure data may be needed to close the remaining gap.

\vspace*{-3pt}
\subsection{Deterministic Selection and Reproducibility}

Finally, given the same test suite and similarity matrix, the \textit{SubmodTSO-greedy} algorithm always selects the same subset, regardless of how many times it is executed. \textit{LTM}, by contrast, relies on a genetic algorithm whose stochastic search must be repeated multiple times to produce stable results, with final outputs aggregated across runs~\cite{pan2024ltm}. Also, \textit{FAST} relies on a greedy algorithm that is randomly initialized because it does not optimize an explicit objective when choosing the first item. As a result, the selected subset is not reproducible across runs, making incremental reasoning and analysis more difficult. In contrast, a deterministic method enables incremental refinement of the selected subset. If a practitioner determines that certain selected test cases never reveal faults, those tests can be removed or replaced without affecting the remaining selections. Stochastic methods do not provide this guarantee, as repeated runs may yield different subsets even under the same configuration. Determinism also matters in continuous integration pipelines, where test selection decisions are expected to be stable and auditable across builds. A method that produces different subsets on each invocation complicates both debugging and compliance.

\section{Threats to Validity}\label{sec:threats}

\noindent
{\bf Internal Validity:}
The first threat concerns the test representation used in the TCP comparison. 
\textit{SubmodTSO} operates on a cosine-similarity matrix derived from UniXcoder embeddings, whereas FAST uses locality-sensitive minhashing over shingled test code. Because minhashing is FAST's core contribution and the representation that defines its published performance, adopting it for \textit{SubmodTSO} would conflate the effect of the objective function with the effect of the representation. We therefore compare each method under its own best representation, which means the TCP results reflect the combined effect of representation and selection algorithm rather than the selection algorithm alone.

The second threat is embedding truncation. Test methods that exceed the embedding model's context window (512 tokens for UniXcoder) are truncated from the end, potentially discarding distinguishing code. This truncation affects both \textit{SubmodTSO} and LTM equally, since both methods utilize the same embeddings, so it does not advantage either method. A model with a larger context window could improve the quality of the similarity matrix and, consequently, the fault detection rate of both approaches.

\noindent
{\bf External Validity:}
Defects4J, a benchmark made up only of Java projects, is used in all studies. The \textit{SubmodTSO} framework itself does not rely on the programming language of the underlying test cases; instead, it uses a similarity matrix as its input. Therefore, the existence of a code embedding model that generates high-quality similarity estimates for that language is necessary for generalization to other languages. We anticipate that this condition will be satisfied for the majority of common languages due to the quick development of multilingual code models; however, we have not conducted an empirical verification of this.
Also, Defects4J subjects are small-to-moderate open-source Java projects (2–179 KLoC). Whether the observed effectiveness–efficiency balance generalizes to larger, multilingual industrial systems remains an open question.

\section{Conclusion}\label{sec:conclusion}

This paper presents \textit{SubmodTSO}, a framework that formulates black-box test suite optimization as monotone submodular maximization. Under this formulation, \textit{SubmodTSO} enables efficient optimization with deterministic solutions and a $(1-1/e)$-approximation guarantee for test suite minimization. On the Defects4J benchmark, facility location and log-determinant objectives match or outperform the fault detection rate of state-of-the-art LTM while running 12--26$\times$ faster, and outperform all five FAST variants in APFD for TCP by 7--22 percentage points, showing that the iterative ``select the most dissimilar test'' strategy used by many diversity-based testing techniques is, at its core, greedy submodular maximization. Future work includes incorporating historical test outcomes to enable adaptive optimization across software revisions, evaluating \textit{SubmodTSO} on additional programming languages and benchmarks, and integrating diversity and structural coverage into a unified submodular objective while preserving theoretical guarantees.




\begin{thebibliography}{99}

\bibitem{do10sep}
H.~Do, S.~Mirarab, L.~Tahvildari, and G.~Rothermel, ``The effects of time constraints on test case prioritization: A series of controlled experiments,'' \emph{IEEE Transactions on Software Engineering}, 2010.

\bibitem{yoo2012regression}
S.~Yoo and M.~Harman, ``Regression testing minimization, selection and prioritization: A survey,'' \emph{Software Testing, Verification and Reliability}, vol.~22, no.~2, pp.~67--120, 2012.

\bibitem{rothermel2002empirical}
G.~Rothermel, M.~J.~Harrold, J.~Von~Ronne, and C.~Hong, ``Empirical studies of test-suite reduction,'' \emph{Software Testing, Verification and Reliability}, vol.~12, no.~4, pp.~219--249, 2002.

\bibitem{rothermel1999prioritization}
G.~Rothermel, R.~H.~Untch, C.~Chu, and M.~J.~Harrold, ``Test case prioritization: An empirical study,'' in \emph{Proc. IEEE Int. Conf. Softw. Maint. (ICSM)}, Oxford, UK, 1999, pp.~179--188.

\bibitem{rothermel2001prioritizing}
G.~Rothermel, R.~H.~Untch, C.~Chu, and M.~J.~Harrold, ``Prioritizing test cases for regression testing,'' \emph{IEEE Transactions on Software Engineering}, vol.~27, no.~10, pp.~929--948, 2001.

\bibitem{elbaum2002test}
S.~Elbaum, A.~G.~Malishevsky, and G.~Rothermel, ``Test case prioritization: A family of empirical studies,'' \emph{IEEE Transactions on Software Engineering}, vol.~28, no.~2, pp.~159--182, 2002.

\bibitem{pan2022test}
R.~Pan, M.~Bagherzadeh, T.~A.~Ghaleb, and L.~Briand, ``Test case selection and prioritization using machine learning: A systematic literature review,'' \emph{Empirical Software Engineering}, 2022.

\bibitem{henard2016comparing}
C.~Henard, M.~Papadakis, M.~Harman, Y.~Jia, and Y.~Le~Traon, ``Comparing white-box and black-box test prioritization,'' in \emph{Proc. 38th Int. Conf. Softw. Eng. (ICSE)}, 2016, pp.~523--534.

\bibitem{miranda2018fast}
B.~Miranda, E.~Cruciani, R.~Verdecchia, and A.~Bertolino, ``FAST approaches to scalable similarity-based test case prioritization,'' in \emph{Proc. 40th Int. Conf. Softw. Eng. (ICSE)}, Gothenburg, Sweden, 2018.

\bibitem{cruciani2019scalable}
E.~Cruciani, B.~Miranda, R.~Verdecchia, and A.~Bertolino, ``Scalable approaches for test suite reduction,'' in \emph{Proc. 41st IEEE/ACM Int. Conf. Softw. Eng. (ICSE)}, 2019.

\bibitem{chen2010art}
T.~Y.~Chen, F.-C.~Kuo, R.~G.~Merkel, and T.~H.~Tse, ``Adaptive random testing: The ART of test case diversity,'' \emph{Journal of Systems and Software}, vol.~83, no.~1, pp.~60--66, 2010.

\bibitem{Harman2011morto}
M.~Harman, ``Making the case for MORTO: Multi objective regression test optimization,'' in \emph{Proc. IEEE 4th Int. Conf. Softw. Testing, Verification and Validation Workshops}, 2011, pp.~111--114.

\bibitem{chen2004art}
T.~Y.~Chen, H.~Leung, and I.~K.~Mak, ``Adaptive random testing,'' in \emph{Advances in Computer Science --- ASIAN 2004}, ser. Lecture Notes in Computer Science, vol.~3321.\ Springer, 2004, pp.~320--329.

\bibitem{liu2011user}
Y.~Liu, K.~Wang, W.~Wei, B.~Zhang, and H.~Zhong, ``User-session-based test cases optimization method based on agglutinate hierarchy clustering,'' in \emph{Proc. Int. Conf. Internet of Things and 4th Int. Conf. Cyber, Physical and Social Computing}.\ IEEE, 2011, pp.~413--418.

\bibitem{hemmati2015industrial}
H.~Hemmati and L.~Briand, ``An industrial investigation of similarity measures for model-based test case selection,'' \emph{Empirical Software Engineering}, vol.~20, no.~3, pp.~559--597, 2015.

\bibitem{hemmati2013achieving}
H.~Hemmati, A.~Arcuri, and L.~Briand, ``Achieving scalable model-based testing through test case diversity,'' \emph{ACM Transactions on Software Engineering and Methodology}, vol.~22, 2013.

\bibitem{li2021aga}
F.~Li, J.~Zhou, Y.~Li, D.~Hao, and L.~Zhang, ``AGA: An accelerated greedy additional algorithm for test case prioritization,'' \emph{IEEE Transactions on Software Engineering}, 2021.

\bibitem{spieker2017reinforcement}
H.~Spieker, A.~Gotlieb, D.~Marijan, and M.~Mossige, ``Reinforcement learning for automatic test case prioritization and selection in continuous integration,'' in \emph{Proc. 26th ACM SIGSOFT Int. Symp. Softw. Testing Anal. (ISSTA)}, 2017, pp.~12--22.

\bibitem{Chen2024}
J.~Chen, Y.~Gu, S.~Cai, H.~Chen, and J.~Chen, ``A novel test case prioritization approach for black-box testing based on K-medoids clustering,'' \emph{Journal of Software: Evolution and Process}, vol.~36, no.~4 

\bibitem{dinucci2020test}
D.~Di~Nucci, A.~Panichella, A.~Zaidman, and A.~De~Lucia, ``A test case prioritization genetic algorithm guided by the hypervolume indicator,'' \emph{IEEE Transactions on Software Engineering}, vol.~46, no.~6 

\bibitem{pan2023atm}
R.~Pan, T.~A.~Ghaleb, and L.~Briand, ``ATM: Black-box test case minimization based on test code similarity and evolutionary search,'' in \emph{Proc. 45th IEEE/ACM Int. Conf. Softw. Eng. (ICSE)}, 2023.

\bibitem{pan2024ltm}
R.~Pan, T.~A.~Ghaleb, and L.~C.~Briand, ``LTM: Scalable and black-box similarity-based test suite minimization based on language models,'' \emph{IEEE Transactions on Software Engineering}, 2024.

\bibitem{krause2014submodular}
A.~Krause and D.~Golovin, ``Submodular function maximization,'' in \emph{Tractability: Practical Approaches to Hard Problems}, 2014.

\bibitem{nemhauser1978analysis}
G.~L.~Nemhauser, L.~A.~Wolsey, and M.~L.~Fisher, ``An analysis of approximations for maximizing submodular set functions---I,'' \emph{Mathematical Programming}, vol.~14, no.~1, pp.~265--294, 1978.

\bibitem{feige1998threshold}
U.~Feige, ``A threshold of $\ln n$ for approximating set cover,'' \emph{Journal of the ACM}, vol.~45, no.~4, pp.~634--652, 1998.


\bibitem{minoux1978accelerated}
M.~Minoux, ``Accelerated greedy algorithms for maximizing submodular set functions,'' in \emph{Optimization Techniques}, 1978.

\bibitem{mirzasoleiman2015lazier}
B.~Mirzasoleiman, A.~Badanidiyuru, A.~Karbasi, J.~Vondr{\'a}k, and A.~Krause, ``Lazier than lazy greedy,'' in \emph{Proc. 29th AAAI Conf. Artif. Intell. (AAAI)}, 2015, pp.~1812--1818.

\bibitem{leskovec2007cost}
J.~Leskovec, A.~Krause, C.~Guestrin, C.~Faloutsos, J.~VanBriesen, and N.~Glance, ``Cost-effective outbreak detection in networks,'' in \emph{Proc. ACM SIGKDD Int. Conf. Knowl. Discov. Data Min.}, 2007.

\bibitem{lin2011class}
H.~Lin and J.~Bilmes, ``A class of submodular functions for document summarization,'' in \emph{Proc. 49th Annu. Meeting Assoc. Comput. Linguistics: Human Language Technologies}, 2011, pp.~510--520.

\bibitem{krause2008efficient}
A.~Krause, J.~Leskovec, C.~Guestrin, J.~VanBriesen, and C.~Faloutsos, ``Efficient sensor placement optimization for securing large water distribution networks,'' \emph{Journal of Water Resources Planning and Management}, vol.~134, no.~6, pp.~516--526, 2008.

\bibitem{wei2015submodularity}
K.~Wei, R.~Iyer, and J.~Bilmes, ``Submodularity in data subset selection and active learning,'' in \emph{Proc. Int. Conf. Mach. Learn. (ICML)}, 2015.

\bibitem{bilmes2022submodularity}
J.~Bilmes, ``Submodularity in machine learning and artificial intelligence,'' arXiv:2202.00132, 2022.

\bibitem{cornuejols1983uncapacitated}
G.~Cornu{\'e}jols, G.~L.~Nemhauser, and L.~A.~Wolsey, ``The uncapacitated facility location problem,'' Cornell Univ., Tech. Rep., 1983.

\bibitem{jegelka2011submodularity}
S.~Jegelka and J.~Bilmes, ``Submodularity beyond submodular energies: Coupling edges in graph cuts,'' in \emph{Proc. IEEE Conf. Comput. Vis. Pattern Recognit. (CVPR)}, 2011, pp.~1897--1904.

\bibitem{kulesza2010structured}
A.~Kulesza and B.~Taskar, ``Structured determinantal point processes,'' in \emph{Advances in Neural Information Processing Systems (NIPS)}, vol.~23, 2010, pp.~1171--1179.

\bibitem{anari2020isotropy}
N.~Anari and M.~Derezi{\'n}ski, ``Isotropy and log-concave polynomials: Accelerated sampling and high-precision counting of matroid bases,'' in \emph{Proc. IEEE 61st Annu. Symp. Found. Comput. Sci. (FOCS)}, 2020.

\bibitem{just2014defects4j}
R.~Just, D.~Jalali, and M.~D.~Ernst, ``Defects4J: A database of existing faults to enable controlled testing studies for Java programs,'' in \emph{Proc. Int. Symp. Softw. Testing Anal. (ISSTA)}, 2014, pp.~437--440.

\bibitem{feng2020codebert}
Z.~Feng, D.~Guo, S.~Tang, N.~Duan, M.~Gong, L.~Shou, B.~Qin, T.~Liu, D.~Jiang, and M.~Zhou, ``CodeBERT: A pre-trained model for programming and natural languages,'' in \emph{Findings of EMNLP}, 2020 

\bibitem{guo2021graphcodebert}
D.~Guo, S.~Ren, S.~Lu, Z.~Feng, D.~Tang, S.~Liu, L.~Zhou, N.~Duan, A.~Svyatkovskiy, S.~Fu, M.~Tufano, S.~K.~Deng, C.~Clement, D.~Drain, N.~Sundaresan, J.~Yin, D.~Jiang, and M.~Zhou, ``GraphCodeBERT: Pre-training code representations with data flow,'' in \emph{Proc. ICLR}, 2021.

\bibitem{guo2022unixcoder}
D.~Guo, S.~Lu, N.~Duan, Y.~Wang, M.~Zhou, and J.~Yin, ``UniXcoder: Unified cross-modal pre-training for code representation,'' in \emph{Proc. ACL}, 2022, pp.~7212--7225.

\bibitem{li2023starcoder}
R.~Li, L.B.~Allal, Y.~Zi \emph{et al.}, ``StarCoder: May the source be with you!,'' arXiv:2305.06161, 2023.

\bibitem{tmb2026falcon}
T.~Mensah-Boateng, J.~Yuan, H.~Do, ``FALCON: Efficient Test Case Prioritization via Submodular Optimization,'' in \emph{Proc. ICST}, 2026.

\bibitem{tmb2026submodgit}
T. Mensah-Boateng, J. Yuan, and H. Do, \emph{SubmodTSO: Effective Blackbox Test Suite Optimization using Submodular Objectives}, Zenodo, 2026. DOI: \url{[https://doi.org/10.5281/zenodo.21938737]}.

\end{thebibliography}
\end{document}